\documentclass[12pt]{article}
\usepackage{amsmath}
\usepackage{graphicx}
\usepackage{epsfig}
\usepackage{amsmath}
\usepackage{amssymb}
\usepackage{graphics,epstopdf}
\usepackage{amsfonts}
\usepackage{amsthm}
\usepackage[usenames]{color}
\usepackage{float}

\definecolor{AV}{rgb}{0.65,0.0,0}
\definecolor{GC}{rgb}{0,0.0,0.65}
\definecolor{WS}{rgb}{0,0.65,0}

\usepackage[
      colorlinks=true,
      linkcolor=blue,
      urlcolor=blue,
      filecolor=blue,
      citecolor=red,
      pdfstartview=FitV,
      pdftitle={},
      pdfauthor={},
      pdfsubject={},
      pdfkeywords={},
      pdfpagemode=None,
      bookmarksopen=true
]{hyperref}

\newcommand{\bm}{\begin{multiline}}
\newcommand{\beq}{\begin{equation}}
\newcommand{\eeq}{\end{equation}}
\newcommand{\beqs}{\begin{eqnarray}}
\newcommand{\eeqs}{\end{eqnarray}}

\begin{document}

\thispagestyle{empty}

\hfill{}

\hfill{}

\hfill{}

\vspace{32pt}

\begin{center}

\textbf{\Large Circular orbits of charged particles around a Kiselev black hole sourced by a magnetic monopole in power-Maxwell electrodynamics}
\vspace{48pt}

\textbf{ Cristian Stelea,}\footnote{E-mail: \texttt{cristian.stelea@uaic.ro}}
\textbf{Vitalie Lungu, }\footnote{Corresponding author e-mail: \texttt{vitalie.lungu@uaic.ro}}
\textbf{Marina-Aura Dariescu,}\footnote{E-mail: \texttt{marina@uaic.ro}}

\vspace*{0.2cm}

\textit{$^1$ Department of Exact and Natural Sciences, Institute of Interdisciplinary Research,}\\[0pt]
\textit{``Alexandru Ioan Cuza" University of Iasi}\\[0pt]
\textit{11 Bd. Carol I, Iasi, 700506, Romania}\\[.5em]

\textit{$^{2,3}$ Faculty of Physics, ``Alexandru Ioan Cuza" University of Iasi}\\[0pt]
\textit{11 Bd. Carol I, Iasi, 700506, Romania}\\[.5em]

\end{center}

\vspace{30pt}

\begin{abstract}
We consider the dynamics of charged particles around a black hole whose metric has been obtained within a reinterpretation of the Kiselev geometry in the context of nonlinear electrodynamics. For the geometry sourced by a magnetic monopole, the particle’s trajectory is located on the surface of a Poincar\'e cone. In the presence of the magnetic charge, which is related to the Kiselev parameter, the polar and the radial motions show a rich structure. A special attention is given to stable circular orbits. We discuss in detail the epicyclic frequencies and the possible resonances. In order to impose constrains on the model's parameters and find the preferred orbital radius, we confront the theoretical predictions with observational twin–peak quasi-periodic oscillation  (QPO) data from a set of black hole sources. 
\end{abstract}

\baselineskip 1.5em

\newpage

\section{Introduction}

Recent astrophysical observations such as those from supernovae (Type Ia)  \cite{Riess,Perlmutter}, cosmic microwave background radiation (CMBR) \cite{WMAP1,Planck}, Baryon acoustic oscillations (BAO) \cite{BAO1} and the Hubble measurements are suggesting an accelerating expansion of our Universe, which may be explained by the presence of dark energy. The dark energy is modeled as a fluid with the state equation of the form $P=w\rho$, where $w$ is the state parameter, $P$ is the isotropic pressure, while $\rho$ is the energy density of dark matter.  In General Relativity, the accelerated expansion of the Universe requires then a component with sufficiently negative pressure, usually described by equation of state parameter satisfying $w<-\frac{1}{3}$. For example, the standard cosmological model ($\Lambda CDM$) interprets dark energy as a cosmological constant $\Lambda$ with equation of state $w=-1$ (see for instance  \cite{Padmanabhan:2002ji}).

More than twenty years ago, a spherically-symmetric static solution of Einstein equations, describing black holes surrounded by `quintessence'-like fluids has been found by Kiselev \cite{Kiselev:2002dx}. The Kiselev geometry is sourced by an anisotropic fluid \cite{Visser:2019brz}. One should note however that black holes embedded in anisotropic fluids were first described by Brown and Husain in \cite{Brown:1997jv} as ``black holes with short hair''. They correspond to spherically symmetric black hole solutions for Einstein gravity coupled to anisotropic fluids. In the regime where the parameter $k<\frac{1}{2}$ the same fluid solution from  \cite{Brown:1997jv} was later rediscovered by Kiselev as the so-called black hole solution surrounded by a ``quintessence'' fluid. In order to describe the accelerated expansion of the Universe, the Kiselev parameter of state must be restricted such that  $w \in [ -1 , -1/3]$.

More recently, the Kiselev geometry has been reinterpreted as an exact solution in the context of nonlinear electrodynamics \cite{Dariescu:2022kof} and the motion of charged particles in this background was studied in \cite{Dariescu:2023twk}.  Instead of the usual Maxwell Lagrangean $L=-F_{\mu\nu}F^{\mu\nu}$ in this case one considers a more general theory of the form $L=L(F)$, which depends only on the first electromagnetic invariant, $F=F_{\mu\nu}F^{\mu\nu}$ and not on the second invariant $F_{\mu\nu}(\star F)^{\mu\nu}$. This greatly simplifies the field equations of the nonlinear electromagnetic field.  In \cite{Dariescu:2022kof} the study was confined to the so-called power-Maxwell theory \cite{Hassaine:2008pw} - \cite{Hendi:2016usw}, described by a Lagrangian of the form  $-\beta (F_{\mu\nu}F^{\mu\nu})^{\alpha}$, where $\beta$ is a coupling constant that has to be introduced in order to have a positive energy density of the nonlinear Maxwell field. The Kiselev solution in power-Maxwell theory \cite{Dariescu:2022kof} corresponds then to a black hole in the power-Maxwell theory,  However, for the nonlinear electromagnetic field to act effectively as a dark energy fluid one has to restrict the values of the parameters accordingly.

In the present work, we extend the analysis performed in \cite{Dariescu:2023twk} and study the orbital dynamics of electrically charged test particles in the background of a Kiselev geometry that is sourced by a nonlinear electromagnetic field in the power-Maxwell theory. We chose a magnetic ansatz for the nonlinear electromagnetic field, such that the Kiselev black hole geometry is sourced by a magnetic charge in the power-Maxwell theory.

The structure of the paper is as follows: in the next section we introduce the Kiselev geometry sourced by a magnetic charge in the power-Maxwell theory and present some of its properties. In Section $3$ we study the equations of motion for charged test particles in this geometry and analyze the possible motions of the electrically charged test particles. Their trajectories are generally located on a Poincar\'e cone.  In section $4$ we study the corresponding epicyclic frequencies, their resonances and the periapsis shift. The epicyclic motion is
very important since it can be correlated with observational data. For instance, the radial and latitudinal epicyclic frequencies have been used to explain the high frequency (HF) of quasi-periodic oscillations (QPOs) of the X-ray power density observed in microquasars. As an illustrative example, we have used the $ER4$ model applied for the case corresponding to $p=1$.  The final section is dedicated to conclusions and avenues for further work.

\section{The Kiselev geometry in the power-Maxwell theory}

In order to describe a black hole embedded in the so-called ``quintessence'', one of the most popular model is based on the so-called Kiselev geometry which has the following static four-dimensional line-element  \cite{Kiselev:2002dx}:
\begin{equation}
ds^2= - g(r)dt^2+\frac{dr^2}{g(r)} + r^2 ( d \theta^2 + \sin^2 \theta d \varphi^2)
\label{kiselev} \; ,
\end{equation}
with the metric function:
\begin{equation}
g(r) = 1 -\frac{2M}{r} - \frac{k}{r^{3 w +1}}
\label{g0}
\end{equation}
In the original Kiselev approach, the ``quintessence''-like source is considered to be an anisotropic fluid characterized by the positive parameter $k$, which is related to the energy density and the pressures by the relations:
\begin{equation}
\rho = - \frac{3kw}{r^{3(w+1)}} = - p_r, \quad p_{\theta} = p_{\varphi}=-\frac{3(3w+1)kw}{2r^{3(w+1)}} \; .
\end{equation}
The equation of state parameter $w$ should should be in the range $w \in [ -1 , -1/3]$, in order to induce an accelerated expansion of the Universe.

Recently, the same geometry has been obtained within a reinterpretation of the Kiselev geometry in the context of nonlinear electrodynamics theories \cite{Dariescu:2022kof} (see also \cite{Lee:2026cit}). The nonlinear electrodynamics theory is the so-called power-Maxwell theory \cite{Hassaine:2008pw}, \cite{Gonzalez:2009nn}. The full action is given by:
\begin{equation}
I=-\frac{1}{16\pi G}\int_{\cal V}d^4x\sqrt{-g}\left(R- \beta F^{\alpha}\right)-\frac{1}{8\pi G}\int_{\partial {\cal V}}d^3x\sqrt{-\gamma}K+I_{bd},
\label{actionfull}
\end{equation}
where $F=F_{\mu\nu}F^{\mu\nu}$, $K$ is the usual Gibbons-Hawking boundary term and $I_{bd}$ refer to possible counterterm-like terms needed to render the full action finite. The electromagnetic Lagrangian has been defined here as $-\beta (F_{\mu\nu}F^{\mu\nu})^{\alpha}$, where $\beta$ is a coupling constant that has to be introduced in order to have a positive energy density of the nonlinear Maxwell field. 

By solving the corresponding system of equations, it was shown in  \cite{Dariescu:2022kof} that a 
spherically-symmetric geometry of the Kiselev form (\ref{kiselev}) with the metric function:
\begin{equation}
f(r) = 1-\frac{2M}{r}-kr^p \; .
\label{f}
\end{equation}
can be sourced by a magnetic monopole with the electromagnetic potential:
\begin{equation}
A_{\varphi} = Q_m(1-\cos\theta) \; ,
\label{A}
\end{equation}
where $Q_m$ is the magnetic charge. Note that in this case the electromagnetic invariant $F=F_{\mu\nu}F^{\mu\nu}$ is always positive  \cite{Dariescu:2022kof}, leading to a positive energy density of the electromagnetic field for every power $\alpha$, such that the coupling constant $\beta$ can be set to $1$.

By comparing the expressions (\ref{g0}) and (\ref{f}), one may relate the parameters $p$ and $w$ by
$p=-(3w+1)$ and the constrain $w\in[-1 , -\frac{1}{3}]$ leads to $0\leq p\leq 2$. 

On the other hand, let us mention that the positive parameter $k$ has a different interpretation compared to the one in the Kiselev model. Thus, in the context of power-Maxwell theory, this parameter $k$ is related to the magnetic charge as:
\begin{equation}
k \, = \,  \frac{\left(2Q_m^2\right)^{\frac{2-p}{4}}}{2(p+1)} \; .
\label{kQm}
\end{equation}

For $p=2$, one recovers the Schwarzschild–de Sitter geometry and the parameter $k$ is associated with the cosmological constant. On the other hand, for $p>2$, the parameter $k$ is rapidly decreasing with $Q_m$ and small values of $k$ are possible for large values of $Q_m$. As it has been discussed in \cite{Dariescu:2022kof}, for $p<-1$, the parameter $k$ changes sign and the metric function (\ref{f}) tends to 1 for $r \to \infty$.

\begin{figure}[H]
\centering
\includegraphics[width=0.4\textwidth]{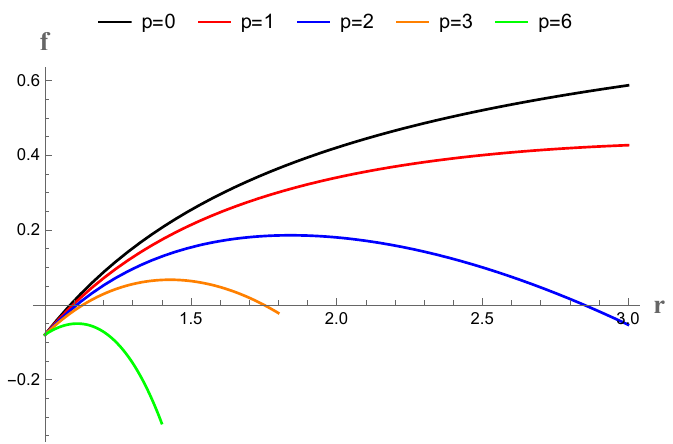}
\includegraphics[width=0.4\textwidth]{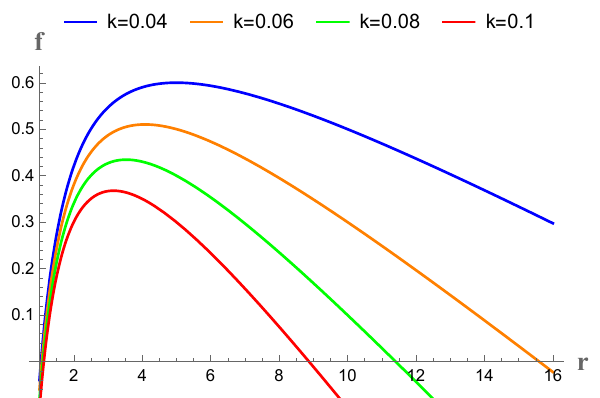}
\caption{The metric function (\ref{f}) for different values of $p$ and $k=0.08$ (left panel) and for different values of $k$ and $p=1$ (right panel).
}
\label{Figf}
\end{figure}

\begin{figure}[H]
\centering
\includegraphics[width=0.4\textwidth]{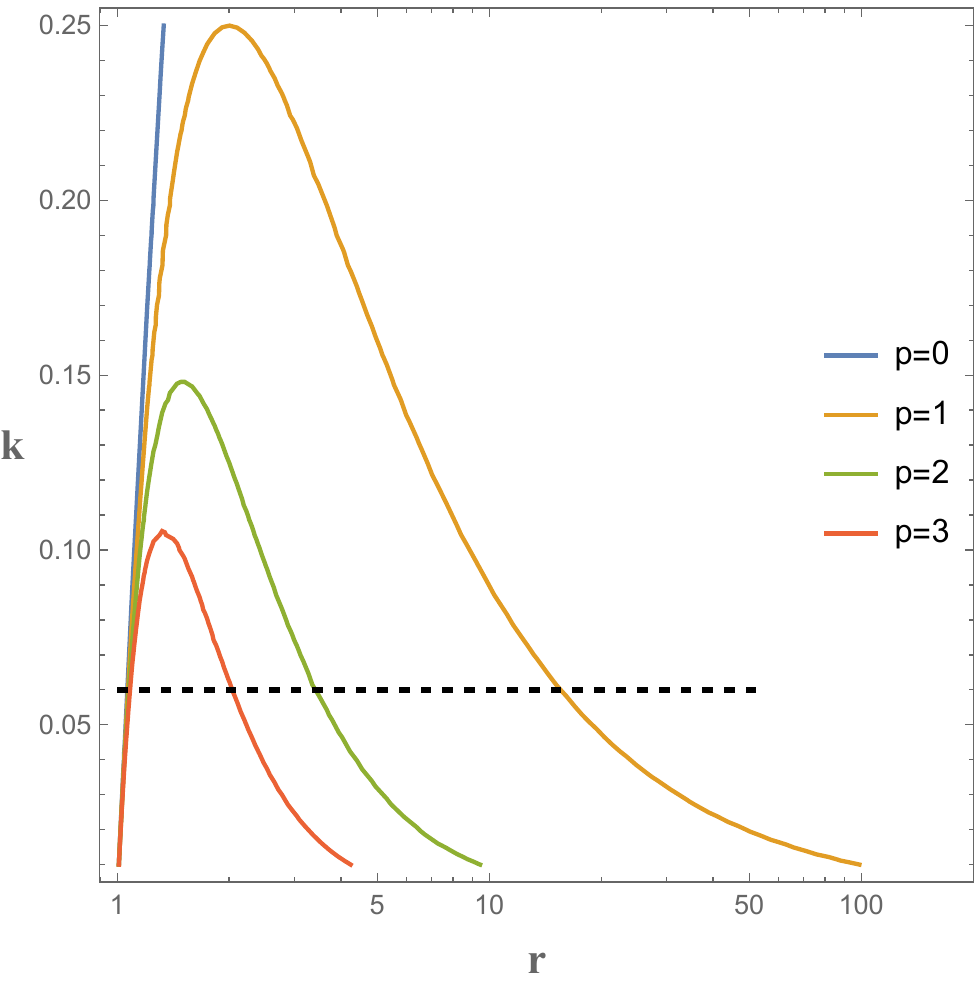}
\caption{Contour plot of $f(r)=0$, with the metric function (\ref{f}), for different values of $p$.
}
\label{Figf0}
\end{figure}

Constrains on the quintessence parameter $k$ can be imposed by discussing the horizons which are given by the positive solutions of the equation $f(r)=0$. Representations of the metric function defined in  (\ref{f}), in terms of $r$, for different values of the parameters $k$ and $p$ are given in the figure \ref{Figf}. As it can be noticed, one can have at most two horizons, namely the black hole horizon $r_-$ and an effective cosmological horizon, located at $r_+ > r_-$. The range of the radial coordinate where the metric function satisfies the relation $f(r) \geq 0$ is $r \in [ r_- , r_+ ]$. Once the values of the parameters $k$ and/or $p$ are increasing, the two horizons come closer to each other and the range of the radial coordinate shrinks. There is a value of $p$, depending on $k$ for which the metric function becomes negative (see the green curve in the left panel). Also, for a given $p$, the parameter $k$ has a critical value above which the metric function is always negative. This behavior can be also noticed in the figure \ref{Figf0} where the contour plot of the expression $f(r)=0$ is given as a function of $r$ and $k$, for different values of $p$.

For the general metric function (\ref{f}), the expressions of the horizons can not be analytically derived. However, one may consider some particular cases.
 
\begin{itemize}

\item{}
Let us consider first the value $p=1$, for which the metric function (\ref{f}) has the simple expression
\begin{equation}
f(r) = 1 -\frac{1}{r}  - k r \; .
\label{p1}
\end{equation}
The radial coordinate is between the two horizons, $r \in [r_- , r_+ ]$, solutions of the equation $f(r) = 0$, being given by the relation
\begin{equation}
r_{\pm} = \frac{1 \pm \sqrt{1-4k}}{2k}
\label{rpm}
\end{equation}
with $k<1/4$. 
In the figure \ref{Figf0}, where the contour plot of the relation $f(r)=0$ is displayed, the horizons are given by the intersections of the horizontal dashed line with the orange plot. 
For $k=k_{max} = 0.25$, one has $r_+ = r_- = 2$.
\item{} In the case $p=2$, one recovers the Schwarzschild–de Sitter geometry, with
\[
f(r) = 1-\frac{1}{r} - k r^2 \, .
\]
One must find the values of the quintessence parameter $k$ so that the cubic equation $f(r) =0$ has three real roots, among which two are positive and correspond to the black hole horizon and to the cosmological one.
The cubic equation
\[
-kr^3 + r -1 =0
\]
has the general form
\[
\alpha r^{3} + \beta r^2 + \gamma r + \delta =0 
\]
and has three real roots if the corresponding discriminant is a positive quantity, i.e.
\[ 18 \alpha \beta \gamma \delta-4 \beta^3 \delta +\beta^2 \gamma^2-4 \alpha \gamma^3-27 \alpha^2 \delta^2 
= k(4-27 k )>0
\]
Thus, the existence of the horizons imposes very small values of the parameter $k$, namely $k<4/27$ (see the green curve in the figure \ref{Figf0}).
\item{} For other cases corresponding to $p>2$, the plot of the metric function (\ref{f}) starts at negative infinity for $r \to 0$, reaches a single maximum in $\tilde{r} = \left[ k p \right]^{-1/p}$
and goes back to negative infinity for large values of $r$.
The equation $f(r)=0$ which gives the horizons becomes
\[
- k r^{p+1} + r -1 =0
\]
and, according to Descarte's Rule of Signs which gives the number of positive roots, it has at most two positive solutions. These will be denoted by $r_-$ and $r_+$ and
the range of the radial coordinate is $r \in [ r_- , r_+ ]$.
For example, for $p=3$, the maximum at the metric function is in $\tilde{r} = (3k)^{-1/4}$ and once we impose the condition $f( \tilde{r})>0$ we find the constraint on the parameter $k$:
\[
k < k_{max} = \frac{27}{256}
\]
For $k < k_{max}$, the quartic equation
\[
- k r^4 + r -1 =0
\]
which has two changes of signs has two positive solutions. These correspond to the horizons $r_-$ and $r_+$ so that $r \in [ r_- , r_+ ]$.
In the figure \ref{Figf0}, the horizons are given by the intersections of the horizontal dashed line with the red plot. 
\item{} As we have mentioned, negative values of $p$ can also be considered. In this case, the quintessence parameter $k$ becomes negative. Thus, we shall write the metric function (\ref{f}) as
\begin{equation}
h(r) = 1 - \frac{1}{r} + \frac{|k|}{r^s}
\label{h}
\end{equation}
where we introduced the notation $s=-p>1$.
According to Descarte's Rule of Signs, there may be two positive roots of the equation $h(r)=0$ and these will be denoted by $r_{\pm}$. The metric function (\ref{h}) tends to $1$ for large values of $r$ and the range of the radial coordinate is $r \in [ r_h = r_+ , + \infty)$.
For example, for $s=2$, the situation is similar to the Reissner-Nordstrom case, i.e.
\[
h(r) = 1-\frac{1}{r} + \frac{ |k|}{ r^2} 
\]
and
\[
r_{\pm} = \frac{1 \pm \sqrt{1-4|k|}}{2}
\]
where $|k| \leq 1/4$ and $r_h =r_+$.
\end{itemize}

In the following sections, we shall focus on the case $p \in [0,2]$ which is directly related to Kiselev solution with $w \in [-1/3 , -1]$ but a similar analysis can be performed for negative values of $p$.

\section{The motion of charged test particles in the Kiselev geometry}

\subsection{The equations of motion}

In the case of a particle with specific charge $\varepsilon = q/m$, moving around
a magnetically charged black hole immersed in quintessence, we start with the
Hamiltonian: 
\[
H = \frac{1}{2} g^{\mu\nu} (\pi_{\mu}-\varepsilon A_{\mu})(\pi_{\nu}-\varepsilon A_{\nu}), 
\]
where $\pi_{\mu}=m\dot{x}_{\mu}+qA_{\mu}$  is the canonical momentum and $A_{\mu}$ is the electromagnetic potential which, in our case, has the unique nonzero component (\ref{A}).

Due to symmetry of the spacetime, one can find the conserved quantities, namely the energy $E$ and the angular momentum component $L_z \equiv L$ which are given by the relations:
\begin{equation}
E = f \dot{t} \quad , \quad 
L = r^2 \sin^2 \theta  \dot{\varphi} +  q (1 -  \cos \theta )
\label{EL}
\end{equation}
where $dot$ means the derivatives with respect to the proper time $\tau$. In the followings, we shall consider dimensionless quantities, rescaled against $r_S =2M$.
Even though the spacetime described
by the line element (\ref{kiselev}) is spherically symmetric, because of the presence of the angle dependent term $\varepsilon A_{\varphi} \dot{\varphi}$ in the Lagrangean, the problem of charged particle motion is
axially symmetric.
The magnetic charge $Q_m$ and the particle's specific charge $\varepsilon$ always appear together in the
following relations so that we shall use the notation $q = \varepsilon Q_m$.
The quantity $q$ can be seen as a coupling parameter
responsible for the interaction between the particle's electric charge and the black hole's charge $Q_m$.

In order to find for each coordinate a corresponding differential equation, we apply the same procedure as for the charged particles in the Reissner-Nordstrom space-time with magnetic or electric charges. Using the Carter (separation) constant defined as \cite{Baines:2021qaw}:
\begin{equation}
K = r^4 \dot{\theta}^2 + r^4\sin^2\theta \dot{\varphi}^2 , 
\label{K}
\end{equation}
one obtains the relation:
\begin{equation}
\dot{\theta}^2 = \frac{1}{r^4} \left[  \kappa - \frac{\left[ L - q (1 - \cos \theta ) \right]^2}{\sin^2 \theta} \right]
\end{equation}
where $\kappa = K/(4M^2)$ is the rescaled Carter constant.
On the other hand, the radial equation can be obtained from the normalization condition for timelike geodesics $g_{\mu\nu}\dot{x}^{\mu}\dot{x}^{\nu}=-1$ as being
\begin{equation}
\left( \frac{d r}{d \tau} \right)^2  = E^2 - f \left( 1 + \frac{\kappa}{r^2} \right) 
\label{rt}
\end{equation}
Finally, one may introduce the
Mino time $\gamma$  \cite{Mino:2003yg}, by the relation $d \tau = r^2 d \gamma$ so that the system of quations of motion can be written as:
\begin{equation}
\frac{d t}{d \gamma}  = r^2\frac{E}{f},
\label{tg}
\end{equation}
\begin{equation}
\frac{d \varphi}{d \gamma} = \frac{1}{\sin^2 \theta} \left[ L - q (1 -  \cos \theta ) \right],
\label{phig}
\end{equation}
\begin{equation}
\left( \frac{d \theta}{d \gamma} \right)^2  = \kappa - \frac{\left[ L - q (1 - \cos \theta ) \right]^2}{\sin^2 \theta} \equiv \Theta ( \theta ),
\label{tetg}
\end{equation}
\begin{equation}
\left( \frac{d r}{d \gamma} \right)^2  = r^4 \left[ E^2 - f \left( 1 + \frac{\kappa}{r^2} \right)  \right] \equiv r^4 R(r).
\label{rg}
\end{equation}

\subsection{Types of trajectories}

In the following we shall consider in more detail the possible trajectories of electrically charged particles in this background.

\subsubsection{The polar motion}

The polar motion is described by the equation (\ref{tetg}) where one should impose that $ \Theta ( \theta )$ is positive.
In order to derive the analytical solution, we use the change of function $\cos \theta =x$ and integrate between the turning points $a = \cos \theta_1$ and $b = \cos \theta_2$ where $\Theta (u)$ vanishes. These are solutions of the equation:
\begin{equation}
\left[ \kappa +q^2 \right] x^2 + 2 q (L- q) x  + (L - q)^2 - \kappa = 0.
\label{tetEq}
\end{equation}
being given by:
\begin{equation}
\lbrace a,b \rbrace = \frac{- q(L-q) \pm \sqrt{\Delta}}{\kappa+q^2}
\label{ab}
\end{equation}
where:
\begin{equation}
\Delta = \kappa \left[ \kappa - L (L- 2 q) \right].
\label{Deltath}
\end{equation}
In these assumptions, the relation (\ref{tetg}) can be written as
\[
- \frac{dx}{\sqrt{-(x-a)(x-b)}} = \sqrt{\kappa +q^2} \; d \gamma
\]
and leads, by integration, to the solution
\begin{eqnarray}
\theta (\gamma ) & = & \arccos \left[  \frac{a+b}{2} + \frac{a-b}{2} 
\cos \left[ \sqrt{\kappa +q^2} (\gamma - \gamma_0 )  \right]  \right] \nonumber \\*
& = &
\arccos \left[  \frac{- q(L-q)}{\kappa+q^2} - \frac{\sqrt{\Delta}}{\kappa+q^2}  \cos \left[ \sqrt{\kappa + q^2} (\gamma - \gamma_0 )  \right] \right]
\label{theta}
\end{eqnarray}
By integrating from $\cos \theta_1 = a$ to $\cos \theta_2 =b$, we obtain the period: 
\[
T_{\theta}  = 2 \int^{\theta_2}_{\theta_1} \frac{d \theta}{\Theta ( \theta)} = \frac{2 \pi}{ \sqrt{\kappa +q^2}}
\]
and the corresponding frequency
\begin{equation}
\omega_{\theta} = \frac{\sqrt{\kappa +q^2}}{r^2}
\label{omtheta}
\end{equation}
Keeping the same notations, one can obtain the following solution of the $\varphi-$equation:
\begin{eqnarray}
\varphi (\gamma ) & = & - \frac{1}{\sqrt{\kappa +  q^2}} \int \frac{\left[ L -  q (1-x) \right] dx}{(1-x^2) \sqrt{-(x-a)(x-b)}}
\nonumber \\*
& = &
\varphi_0 + 
\arctan \left[ \sqrt{\frac{1+b}{1+a}} \sqrt{\frac{x-a}{b-x}} \right]
- \arctan \left[ \sqrt{\frac{1-b}{1-a}} \sqrt{\frac{x-a}{b-x}} \right].
\label{phi}
\end{eqnarray}
Note that for $x=a$ or $x=b$ one has $\varphi=\varphi_0=constant$, which means that the motion is purely radial on a cone.
The corresponding frequency is equal to $\omega_{\theta}$, i.e.
\begin{equation}
\omega_{\varphi} = \omega_{\theta} =   \frac{\sqrt{\kappa +q^2}}{r^2}
\label{omtf}
\end{equation}
For $q =0$, the Kiselev black hole is recovered and the above frequencies, with $\kappa =L^2$, have the well known expression $\omega_{\theta} = \omega_{\varphi} = \frac{L}{r^2}$.

Let us mention that the polar motion is due to the Lorentz interaction between the particle's electric charge and the magnetic charge of the black hole, the equation of motion being identical to the one for a charged particle
around a magnetically charged Reissner–Nordstrom black hole \cite{Grunau:2010gd}.

Now, let us impose the constrains $a \in [-1 , 1]$, $b \in [-1 ,1]$ and $\Delta \geq 0$
which are leading to the range of the angular momentum:
\begin{equation}
L \in \left[ L_- , L_+  \right] , 
\label{Lrange}
\end{equation}
where
\begin{equation}
L_{\pm} =  q\pm \sqrt{\kappa +q^2}
\label{Lmp}
\end{equation}
correspond to $\Delta =0$.
Thus, the $\theta-$motion can then be classified according to the range of the angular momentum $L$, as it can be seen in the table \ref{table1}.
We have considered $q<0$, but similar conclusions can be drawn for $q>0$, since the two cases are related by the reflection $q \to -q$, $L \to -L$, $\theta \to \pi-\theta$. The trajectory confined in the northern hemisphere is denoted by $N$, the one in the southern hemisphere by $S$ and by $NE$ or $SE$ if it touches the equatorial plane. The trajectory crossing the equatorial plane is denoted by $NS$.
For $L$ outside the range (\ref{Lrange}), i.e. $L < L_-$ or $L > L_+$, the motion is not possible.

\begin{table}[H]
\centering
\begin{tabular}{|c|c|c|c|}
\hline
$L=L_- $ & $a = b = \frac{q}{\sqrt{\kappa +q^2}}$ & $\theta_1 = \theta_2 \in \left( \frac{\pi}{2} , \pi \right)$ & $S$ \\ \hline
$L_- < L < q - \sqrt{\kappa}$ & $0 > a > b$ & $\frac{\pi}{2} < \theta_1 < \theta_2 \leq \pi$ & $S$ \\ \hline
$L = q - \sqrt{\kappa}$ & $a=0$, \; $b= \frac{2 q \sqrt{\kappa}}{\kappa +q^2}$ & $\theta_1 = \frac{\pi}{2}$, $\theta_2 \in \left( \frac{\pi}{2} , \pi \right)$ & $SE$ \\ \hline
$q- \sqrt{\kappa} < L < q + \sqrt{\kappa}$ & $a>0$, \; $b<0$ & $\theta_1 \in \left[ 0 , \frac{\pi}{2} \right)$, $\theta_2 \in \left( \frac{\pi}{2} , \pi \right]$ & $NS$ \\ \hline
$L = q + \sqrt{\kappa}$ & $a= - \frac{2 q \sqrt{\kappa}}{\kappa +q^2}$, \; $b=0$ & $\theta_1 \in \left( 0 , \frac{\pi}{2} \right)$, $\theta_2 = \frac{\pi}{2}$ & $NE$ \\ \hline
$q + \sqrt{\kappa} < L < L_+$ & $a > b > 0$ & $0 \leq \theta_1 < \theta_2 < \frac{\pi}{2}$ & $N$ \\ \hline
$L=L_+ $ & $a = b = - \frac{q}{\sqrt{\kappa +q^2}}$ & $\theta_1 = \theta_2 \in \left( 0 , \frac{\pi}{2} \right)$ & $N$ \\ \hline
\end{tabular}
\caption{Types of trajectories according to the angular momentum ranges for $q < 0$.}
\label{table1}
\end{table}

As it has been discussed in detail in \cite{Dariescu:2023twk}, the trajectory of the electrically charged particle in the field of a magnetic monopole is confined on the so-called Poincar\'e cone. The axis of this cone is along the direction of the total momentum $\vec{J} = \vec{L} + \vec{S}$, which is constant throughout the particle's motion.
The orbital angular momentum $\vec{L}$ is orthogonal to the radial direction and its magnitude $|\vec{L}|$ is also conserved being related to the Carter constant. The electrically charged particle in presence of a magnetic charge has an angular momentum $\vec{S} = -q\, \hat{e}_r$, with $| \vec{S}| = |q|$, which is directed along the radial direction. Besides $L=L_z$ given in (\ref{EL}), the $z$-component of the total momentum is also a constant of motion, being defined as $J_z=L-q$, where
$J^2 = | \vec{L}|^2 + q^2= \kappa + q^2$. 
The charged particle motion is confined to a cone around the direction of $\vec{J}$ defined by the constant angle between $\vec{J}$ and the radial direction $\hat{e}_r$ as:
\begin{equation}
\cos\alpha = \frac{\vec{J}\cdot\hat{e}_r}{|\vec{J}|} = \frac{| q |}{\sqrt{ \kappa +q^2}} ,
\label{alpha}
\end{equation}
On the other hand,
the angle between the cone axis and the $Oz$ axis is:
\begin{equation}
\cos \psi = \frac{J_z}{J}= \frac{L-q}{\sqrt{ \kappa +q^2}}. 
\label{psi}
\end{equation}

As it can be noticed, the values of the angular momentum is dictating the maximum latitudes of the trajectory and the orientation of the Poincar\'e cone.
For example, for $L= q$, one has $\psi = \pi /2$, and the cone axis is orthogonal to $Oz$.
The maximum latitudes of the trajectories on the vertical cone, $\theta_1$ and $\theta_2$, are symmetric with respect to the equatorial plane being given by:
\[
\cos \theta_{1,2} = \pm \sqrt{\frac{\kappa}{\kappa +q^2}}.
\]
On the other hand, for $L=L_{\pm}$, the cones lie parallel to
the $Oz$ axis and $\theta_1 = \theta_2$. 

\begin{figure}[H]
\centering
\includegraphics[width=0.5\textwidth]{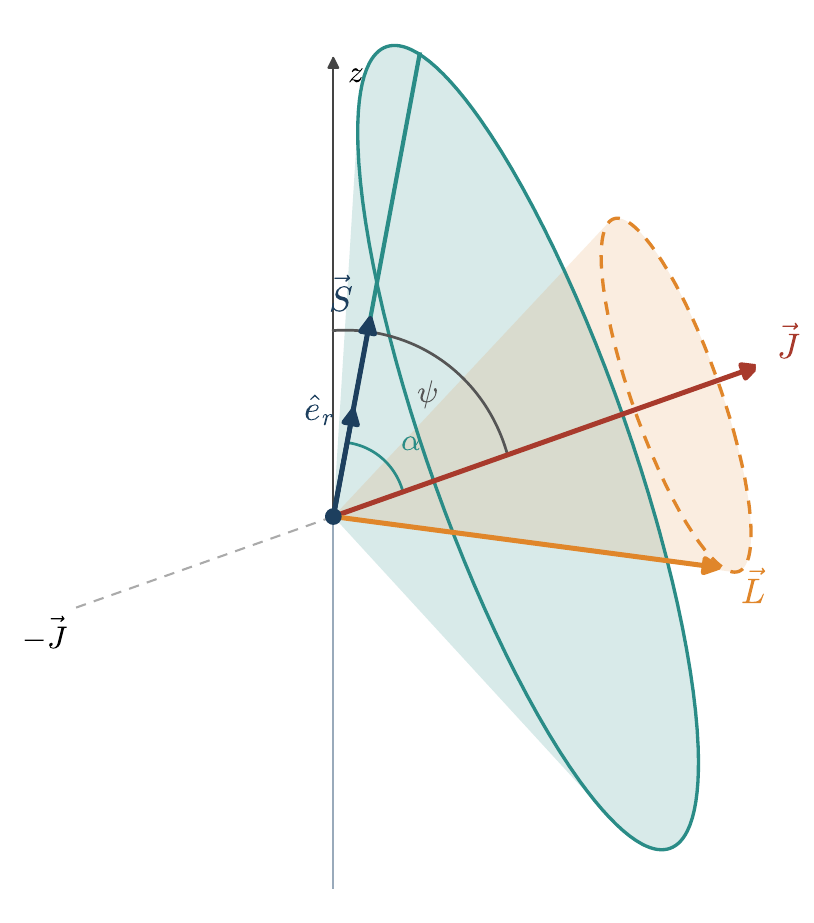}
\caption{The Poincar\'e cone for $q=-1$, $\kappa=4$ and $L=-0.4$. }
\label{FigCone}
\end{figure}

A representation of the Poincar\'e cone is given in the figure \ref{FigCone} (the blue cone). For the numerical values indicated in the caption, the angle $\alpha$ given in (\ref{alpha}) is $\alpha \simeq 63.4^\circ$. Thus, $\hat{e}_r$ sweeps a cone of half-angle $\alpha$ around the conserved total angular momentum $\vec{J}=\vec{L}+\vec{S}$, and the opening angle of the cone is $\chi=2\alpha$. The cone axis makes the angle $\psi \simeq 74.4^\circ$ (defined in (\ref{psi})) with the $Oz$ axis.
The second (orange) cone is described by the orbital angular momentum $\vec{L}$ which is orthogonal to the radial direction and its magnitude is also conserved.

\begin{figure}[H]
\centering
\includegraphics[width=0.8\textwidth]{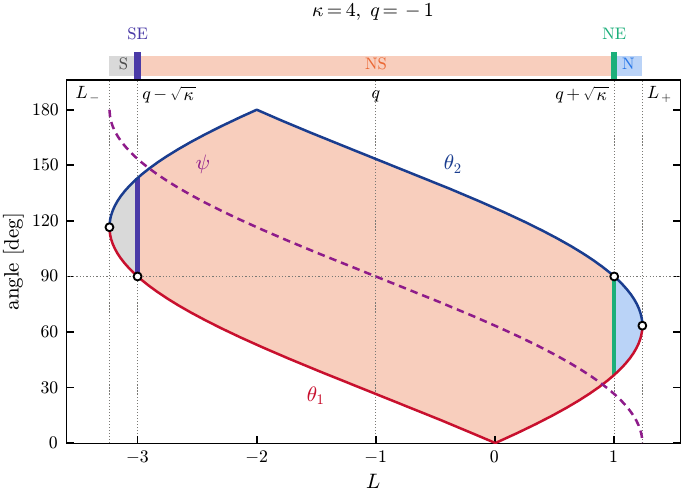}
\caption{The turning latitudes $\lbrace \theta_1 , \; \theta_2 \rbrace$ and the cone inclination $\psi$ as functions of $L$, for $\kappa=4$ and $q=-1$.}
\label{FigLat}
\end{figure}

The dependence of the turning latitudes $\theta_1$ and $\theta_2$ and of the cone inclination $\psi$ on the angular momentum component $L$ is represented in the figure \ref{FigLat}. The solid red and blue lines correspond to $\theta_1$ and $\theta_2$ respectively. The vertical dotted lines correspond to the values of the angular momentum. The classification of the trajectories are explained in table \ref{table1}. As expected, for $L= L_{\pm}$, one has $\theta_1 = \theta_2$. The difference between the latitudes is increasing once $L$ is increasing to the value $L=q-\sqrt{\kappa}$ when $\theta_1 = \pi/2$ and $\theta_2 > \pi/2$. The same happens for $L = q+ \sqrt{\kappa}$ when $\theta_2 = \pi/2$ and the Poincar\'e cone is in the northern hemisphere. 

\subsubsection{The radial motion}

The radial motion is governed by the function $R(r)$ defined in the equation (\ref{rg}), namely 
\begin{equation}
R(r) = E^2 -  f  \left( 1 + \frac{\kappa}{r^2} \right), 
\label{R}
\end{equation}
where the metric function has the general expression (\ref{f}).
The function $R$ should be a positive quantity so that one has to impose the relation $E^2 \geq V$ where the effective potential is
\begin{equation}
V = f  \left( 1 + \frac{\kappa}{r^2} \right) = \left[  1 - \frac{1}{r} - k r^p \right]  \left( 1 + \frac{\kappa}{r^2} \right).
\label{V}
\end {equation}
One may notice that the effective potential (\ref{V}) is depending only on the Carter constant and on the parameters $p$ and $k$ (the last one is related to the magnetic charge $Q_m$), being independent on the particle's charge or angular momentum.

For the study of trajectories structure, one has to find the real positive roots of $R(r)$ situated between the horizons, in order to identify the radial
domains where $R(r) \geq 0$ so that the particle with suitable energy can move.

The corresponding equation $R(r) =0$ is:
\begin{equation}
k r^{p+3} + \kappa k r^{p+1} + (E^2 -1) r^3 + r^2 - \kappa r + \kappa =0,
\label{Req}
\end{equation}
where, according to the equation (\ref{tetg}), the Carter constant $\kappa$ is positive.
Once we fix an integer value of $p>-1$, the number of positive roots can be found by using Descarte's Rule of Signs. The finite radial range bounded by two positive roots of $R(r)$, in which $R(r)$ is positive, defines the domain of stable bound orbits.

For example, for $p=1$, the equation (\ref{Req}) becomes
\begin{equation}
k r^4 + (E^2 -1) r^3 + (1 +  \kappa k ) r^2 - \kappa r + \kappa =0.
\label{Req0}
\end{equation}
Since $k$ is positive, the function increases to positive infinity for $r \to \pm \infty$ and it has at least one local nimimum.
For $E >1$, one has two sign changes, meaning that the number of positive roots is either 0 or 2 and $R(r)$ is negative between them.
On the other hand, for $E <1$, there are four sign changes and the number of positive roots may be 4, 2 or 0. By changing $r$ to $-r$, it turns out that there are no negative roots.
Thus, depending on the values of the parameters, $R(r)$ may have four different real positive roots denoted by $r_1 < r_2 < r_3 <r_4$. If $r_2$ and $r_3$ are between the horizons, these are bounding the region of bound orbits.

\begin{figure}[H]
\centering
\includegraphics[width=0.95\textwidth]{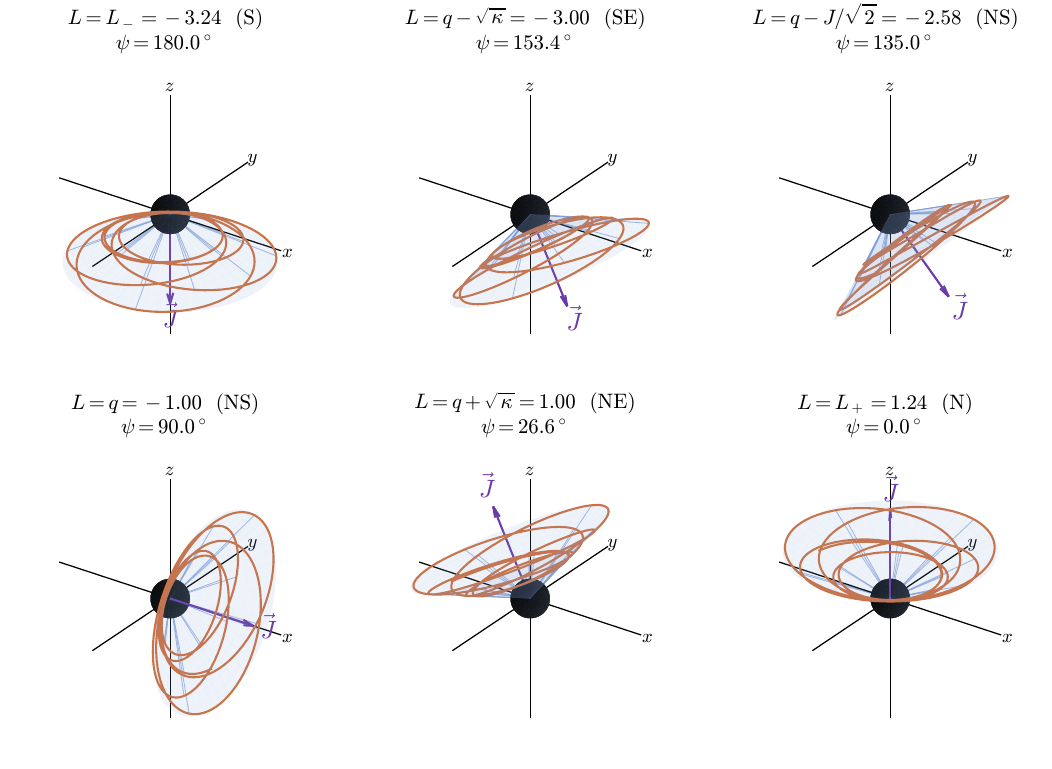}
\caption{Bound orbits of the charged particle for $q=-1$, $\kappa=4$, $p=1$, $k=0.001$, $E^2=0.925$, $J = \sqrt{\kappa + q^2} =\sqrt{5}$ and different values of $L$, covering the S, SE, NS, NE and N types of trajectories defined in table \ref{table1}. The radial motion takes place between $r \simeq 4.61$ and $r \simeq 9.73$. The arrow indicates the direction of the total angular momentum $\vec{J}$ and the shaded surface is the Poincar\'e cone on which the orbit lies.}
\label{FigTraj}
\end{figure}

In the figure \ref{FigTraj}, we show some illustrative examples of bound orbits obtained by numerical integration of the geodesic equations (\ref{tg}--\ref{rg}), for values of the angular momentum in the allowed ranges given in table \ref{table1}.
In each case, the angle $\psi$ is computed with (\ref{psi}). The Poincar\'e cone on which the orbit lies is around the direction of the total mmomentum $\vec{J}$ and its opening angle is $\chi = 2 \alpha \approx 127^{\circ}$ (see the relation (\ref{alpha})).

\subsubsection{Radial circular trajectories and $ISCO$}

Depending on the shape of the potential defined in (\ref{V}), one may have stable or unstable circular orbits. The radial coordinate of the circular orbit should satisfy the relations: $R(r)=0$ and $V^{\prime} =0$, namely:
\begin{eqnarray}
&&
k r^{p+3} + \kappa k r^{p+1} + (E^2 -1) r^3 + r^2 - \kappa r + \kappa =0, \nonumber \\*
&&
pk r^{p+3} +\kappa k (p-2) r^{p+1} -r^2+2 \kappa r - 3 \kappa = 0.
\label{sys}
\end{eqnarray}
This system can be solved in terms of $E^2$ and $\kappa$ the solutions being given by:
\begin{eqnarray}
&&
E^2 = \frac{2r f(r)^2}{2r-3+k(p-2)r^{p+1}}, \nonumber \\*
&&
\kappa = \frac{r^2 (1-pk r^{p+1})}{2r-3+k(p-2)r^{p+1}}.
\label{EK}
 \end{eqnarray}
For each pair $(k , p)$, one has to find the range of $r$ for which the above quantities are positive.

Thus, for a given value of the energy, one has to calculate numerically the constant radial coordinate characterizing the circular orbit using the first equation of (\ref{sys}). We choose the real positive roots located between the black hole's and cosmological horizons. The corresponding value of $\kappa$ computed with the second relation in (\ref{EK}) together with the value of the angular momentum $L$ satisfying the constrain (\ref{Lmp}) will be replaced in (\ref{ab}) in order to find the maximum latitudes of the circular orbit. This is located on a cone with the opening angle $\chi = 2 \alpha$, with $\alpha$ given in (\ref{alpha}). The circular orbit has the radius:
\begin{equation}
R = r \sin \alpha = r \sqrt{\frac{\kappa}{\kappa + q^2}}
\label{Rc}
\end{equation}
and is orthogonal to the cone axis which has an inclination angle from $Oz$ given in (\ref{psi}).

\subsubsection{Conditions for stable circular orbits}

\begin{figure}[H]
\centering
\includegraphics[width=0.4\textwidth]{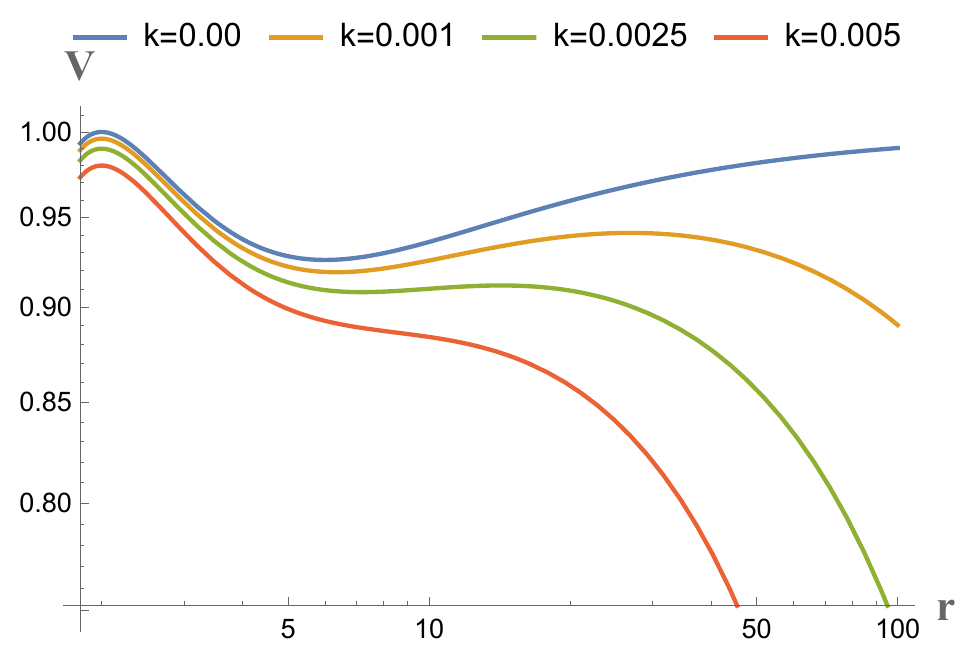}
\includegraphics[width=0.4\textwidth]{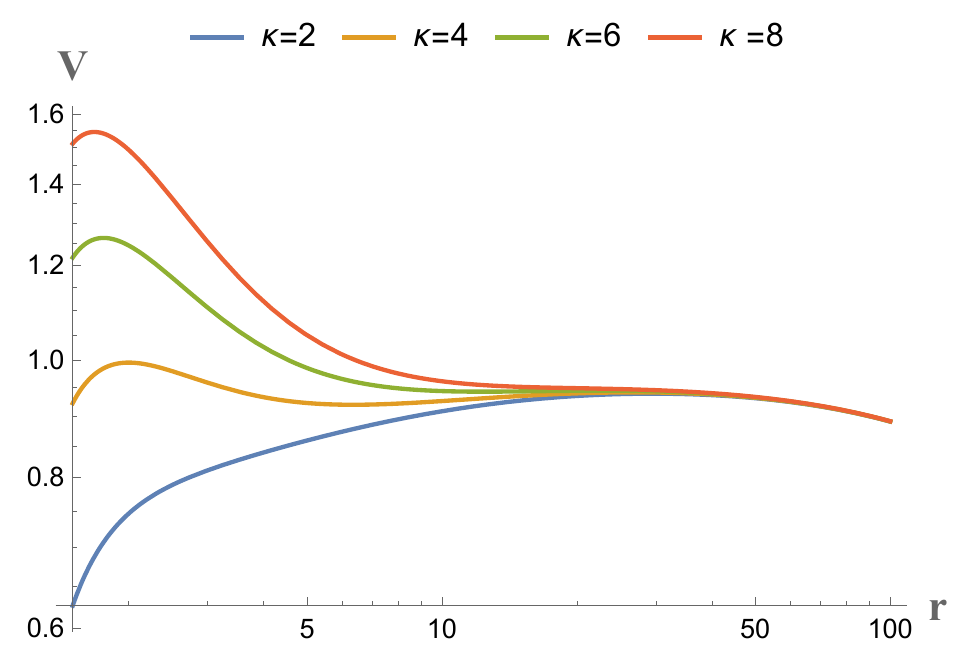}
\caption{{\it Left panel}. The radial profile of the effective potential effective potential (\ref{V}) for $\kappa =4$ and different values of $k$. {\it Right panel}.  The radial profile of the effective potential effective potential for $k=0.001$ and different values of $\kappa$. We considered $p=1$
}.
\label{FigV}
\end{figure}

For $p > 0$, the potential defined in (\ref{V}) is a positive quantity and it vanishes on the horizons solutions of the equation $f(r) =0$. Thus, the potential always has a maximum value betweeen the horizons to which is corresponds an unstable circular orbit.
For each value of $p$, one may look for values of the model's parameters for which the effective potential has a minimum value between two maxima and the particle with suitable energy can be trapped in bound orbits.
An example is given in the figure \ref{FigV}.
As it can be noticed in the left panel, for small values of $k$, a second maximum may appear, close to the cosmological horizon. The particle with the energy given in (\ref{EK}) may follow a stable circular orbit corresponding to the minimum of the potential.
As $k$ increases, the two horizons come closer to each other and the second maximum of the potential decreases until it disappears.
Once the value of $k$ has been fixed, one has to find the range of the rescaled Carter constant, $\kappa$, i.e. $\kappa \in ( \kappa_{min} , \kappa_{max} )$, for which the potential has two maxima and stable orbits are allowed. As $\kappa$ is decreasing, the minimum of the potential is also decreasing and shifts towards the central black hole.
If the parameter $\kappa$ is below $\kappa_{min}$, only one maximum exists (see the blue plot in the right panel of the figure \ref{FigV}). Also, for $\kappa \geq \kappa_{max}$, the first maximum is significantly increased and the minimum of the potential disappears (the red curve in the right panel of the figure \ref{FigV}).

In order to classify the circular orbits, one should compute the second derivative of the potential, i.e.
\begin{equation}
V^{\prime \prime}    = \frac{(1-p)pk r^{p+3} + \kappa \left[ 6r-12 -k(p^2-5p+6)r^{p+1} \right] -2r^2}{r^5}
\end{equation}
and replace the Carter constant with the expression defined in (\Ref{EK}) so that the above expression becomes:
\begin{equation}
V^{\prime \prime}    = \frac{2 \left[ (2-p)pk^2r^{2(p+1)} - p(p+2)kr^{p+2} + (p^2+6p-1)k r^{p+1} + r - 3 \right]}{r^3 \left[ 2r-3-(2-p)kr^{p+1} \right]}.
\label{Vsec}
\end{equation}
The condition for stable circular orbits, $V^{\prime \prime} >0$, leads to ranges for the model's parameters. The relation $V^{\prime \prime} =0$ gives the radial coordinates of the {\it Innermost Stable Circular Orbit} ($ISCO$) and of the {\it Outermost Stable Circular Orbit} ($OSCO$). These are solutions of the equation:
\begin{equation}
(2-p)pk^2r^{2(p+1)} - p(p+2)kr^{p+2} + (p^2+6p-1)k r^{p+1} + r - 3 =0,
\label{isco}
\end{equation}
which constrain from below and above the region where $V^{\prime \prime} \geq 0$.

\begin{figure}[H]
\centering
\includegraphics[width=0.35\textwidth]{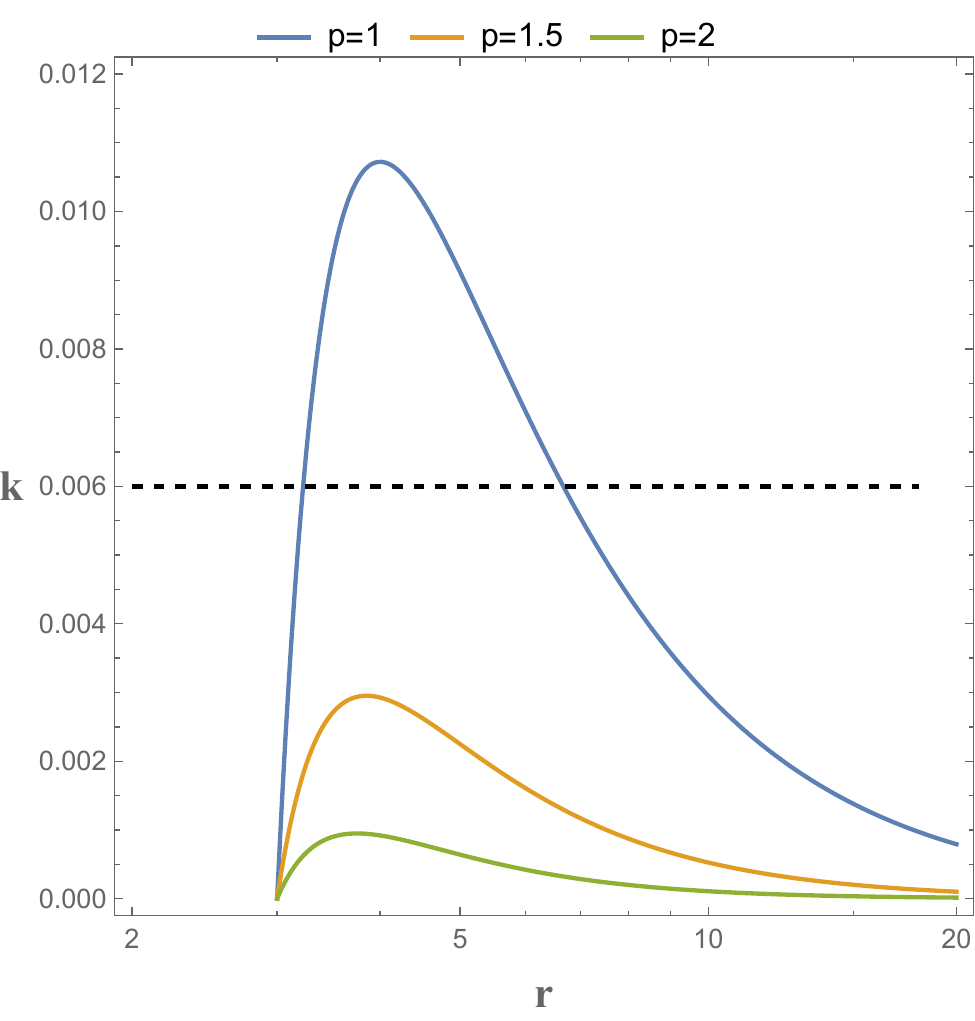}
\includegraphics[width=0.5\textwidth]{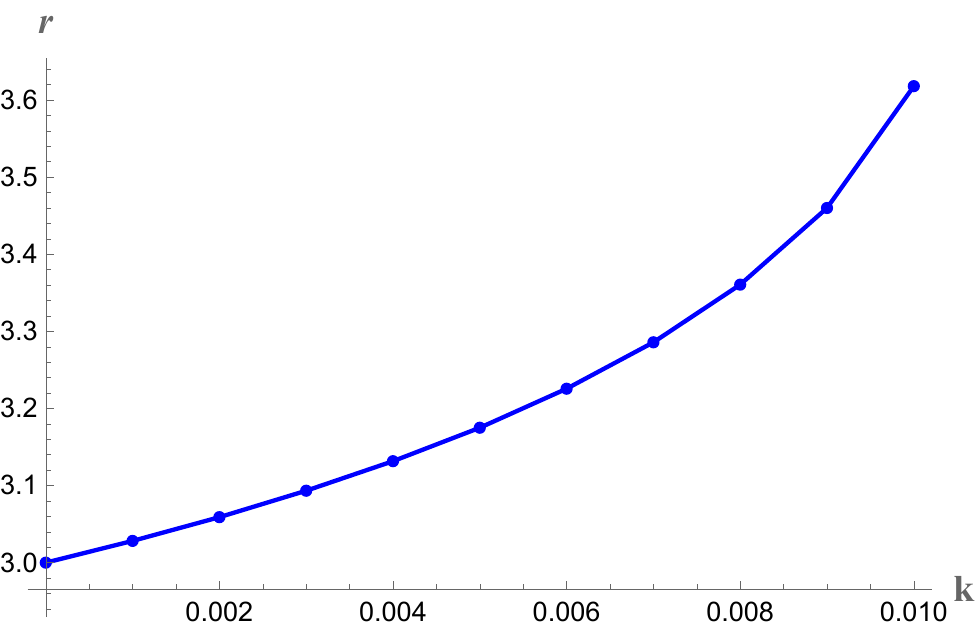}
\caption{{\it Left panel.} Contour plot of the relation (\ref{isco}) for different values of $p$. {\it Right panel.} Representation of $r_{ISCO}$ as a function of $k$, for $p=1$.}
\label{FigQr}
\end{figure}

Deriving an explicit analytical expression for the radial coordinate corresponding to the minimum value of the
effective potential is not straightforward due to the presence of quintessence. Therefore, we use a numerical
approach to illustrate the dependence of the $ISCO$ and $OSCO$ radii with respect to $k$ and $r$ for different values of $p$. An example is given in the figure \ref{FigQr}.
For $k=0$, one has the unique value $r_{ISCO} =3$. Indeed, for $k=0$, the equation (\ref{isco}) is satisfied by the radial value (in units of $2M$) $r_{ISCO} =3$, i.e. $r_{ISCO} =6M$, which is the same as for the Schwarszchild black hole.
Also, let us underline that, for $k=0$, meaning $Q_m =0$, one has the relation $L^2 = \kappa$ leading to $\theta_1 = \theta_2 = \frac{\pi}{2}$. The cone's axis is parallel with $Oz$ and its opening angle defined in (\ref{alpha}) is $\chi = \pi$. Thus, the motion is confined in the equatorial plane.

By inspecting the left panel of the figure \ref{FigQr}, we see that, for each $p$, there is a maximum value of $k$, i.e. $k=k_{max}$, above which no stable orbits exist. With increasing $p$, the value of $k_{max}$ is significantly decreased and consequently the range of the parameter $k$ which allows stable circular orbits is also decreasing. Once the values of $p$ and $k< k_{max}$ are fixed, one has two intersections of the horizontal dashed line of constant $k$ with the corresponding contour plot. The lower solution corresponds to $r_{ISCO}$, while the upper solution is $r_{OSCO}$. For $k=0$, we recover the Schwarzschild case and one has the minimum value of $r_{ISCO}$, i.e. $r_{ISCO} =3$. With increasing $k$, the value of $r_{ISCO}$ is also increasing, as it can be noticed in the right panel of the figure \ref{FigQr}.

Finally, let us mention that similar conclusions can be drawn for $p<0$, even though the effective potential has a different shape, meaning that $V =0 $ in $r = r_h$ and $V \to 1$ for $r \to \infty$. For each value of $s =-p$, one have to find the pairs $\lbrace k , \kappa \rbrace$ for which the potential has a maximum value $V_{max} >1$ followed by a minimum value $V_{min} <1$ so that stable circular orbits are allowed.

\subsubsection{Illustrative examples}

In order to draw some general conclusions, the equation (\ref{isco}) can be analytically solved in terms of $k$ and the solution corresponds to the critical radius
which separates the domain of stable circular orbits from the unstable ones, $r_{ISCO}$. Since the general expression (\ref{Vsec}) is quite complicated to deal with, we shall work out some illustrative examples.

\begin{itemize}

\item{}
In the physically important case corresponding to $p=1$, the Carter constant and the energy are:
\begin{equation}
\kappa = \frac{r^2(1-kr^2)}{2r-3-kr^2} \; , \quad E^2 = \frac{2rf^2}{2r-3-kr^2}.
\label{carter1}
\end{equation} 
These are positive in the radial range:
\[
r \in \left(  \frac{1-\sqrt{1-3k}}{k} , \frac{1}{\sqrt{k}}  \right],
\]
which is between the horizons.  In order to find the stable circular orbit, corresponding to a minimum value of the potential, one has to compute the second derivative :
\begin{equation}
V^{\prime \prime}
= \frac{2 [ k^2r^4-3kr^3+6kr^2+r-3]}{r^3(2r-3-kr^2)},
\end{equation}
whose nominator should also be positive. According to  Descarte's Rule of Signs, this expression has one negative root $r_1$ and 3 positive roots, $r_2<r_3<r_4$ and it is positive for the range $r \in (r_2 , r_3 )$. The values $r_2 = r_{ISCO}$ and $r_3 = r_*$, solutions of  $V^{\prime \prime} =0$, are particularly important since these are bounding the region of stable orbits. On the other hand, the equation $V^{\prime \prime} =0$ can be solved in terms of $k$ and the solutions are:
\[
k_{\pm} = \frac{3(r-2) \pm \sqrt{9r^2-40r+48}}{2r^2}.
\]
The positive solution $k_+ >0$ satisfies the condition $k<1/4$ only for very large values of $r$ beyond the cosmological horizon. In what it concerns $k_-$, this is positive for $r>3$ and its values are below $1/4$. We shall denote it by $k_- = k_{ISCO}$. The expression $k_{ISCO}$ increases from $k_{ISCO} =0$ for $r_{ISCO} =3$ (the Schwarszchild case with $r_{ISCO} = 6M$)
to the maximum value $k_{max} = (3-\sqrt{8})/16$ for $r_{ISCO}=4$ and it decreases afterwards.
One may conclude by saying that all the conditions discussed above are satisfied by very low values of the parameter $k$, i.e. $k \leq (3-\sqrt{8})/16$, the maximum value  $k = k_{max} = (3-\sqrt{8})/16$ corresponding to $r_{ISCO} =4$, which is between the horizons. This can be also noticed in the figure \ref{FigQr}.

\item{}
Finally, for $p=2$, 
the Carter constant and the energy have the expressions:
\begin{equation}
\kappa = \frac{r^2(1-2kr^3)}{2r-3} \; , \quad E^2 = \frac{2rf^2}{2r-3},
\label{carter1}
\end{equation} 
which are positive in the radial range:
\[
r \in \left( \frac{3}{2} , \left( \frac{1}{2k} \right)^{1/3} \right],
\]
with $k<4/27$. However, one has to impose the additional condition $V^{\prime \prime} \geq 0$ for stable orbits. One may notice that the second derivative of the potential:
\[
V^{\prime \prime}
= \frac{2 [ -8 kr^4+15kr^3+r-3]}{r^3(2r-3)}
\]
is positive between the two positive roots of the function at the nominator and these are: $r_{ISCO}$ and $r_*$. The other two roots are complex conjugated.
In terms of $k$, the condition $V^{\prime \prime} \geq 0$ is satisfied for:
\[
k \leq k_{ISCO} = \frac{r-3}{r^3(8r-15)} \; , \quad {\rm for} \quad r>3.
\]
One may easily check that $k_{ISCO}$ is increasing from $k_{ISCO} =0$ for $r=3$ to the maximum value $k_{max} = \frac{16}{16875}$ for which $r_{ISCO} = \frac{15}{4}$ is between the horizons.
Compared to previous case, stable circular orbits exist for much lower values of $k$ and this feature can also be seen in the figure \ref{FigQr}.
\end{itemize}

\section{Epicyclic frequencies}

\subsection{The radial profile of fundamental frequencies}

The epicyclic motion is
very important since it can be correlated with observational data. 
For the charged particle, $\omega_r$ and $\omega_{\theta}$ are the corresponding epicyclic frequencies while $\omega_{\varphi}$ is the Keplerian frequency.
The so-called parametric resonances appear for specific relations between $\omega_r$ and $\omega_{\theta}$.
The first and
strongest resonance is the so-called the $3/2$ one and this case was widely discussed in literature (see for example \cite{Abramowicz:2002xc,Abramowicz:2003xy}). As we are going to observe, the effect of nonlinear electromagnetic field has a deep impact not only on the shape and stability of orbits but also on the resonance condition.

Since our background is stationary spherically symmetric, the radial frequency measured by a local observer can be computed from the second derivative of the effective potential (\ref{V}), given in (\ref{Vsec}), as:
\begin{equation}
\omega_r= \sqrt{ \frac{V^{\prime \prime}}{2} }  =  \left[ \frac{ (2-p)pk^2r^{2(p+1)} - p(p+2)kr^{p+2} + (p^2+6p-1)k r^{p+1} + r - 3}{r^3 \left[ 2r-3-(2-p)kr^{p+1} \right]} \right]^{1/2}.
\label{omegar}
\end{equation}
As we have discussed in the previous section, $\omega_r$ is defined for $ r \in [ r_{ISCO} , r_* ]$ where $V^{\prime \prime} \geq 0$.
On the other hand, unlike $\omega_r$ which depends only on $p$ and on the magnetic charge $Q_m$ contained in the parameter $k$, the frequencies $\omega_{\theta}$ and $\omega_{\varphi}$ defined in (\ref{omtf}) are also depending on the combination of charges $q = \varepsilon Q_m$, being given by:
\begin{equation}
\omega_{\theta} = \omega_{\varphi} = \frac{1}{r^2} \left[ \frac{r^2 (1-pk r^{p+1})}{2r-3+k(p-2)r^{p+1}} + q^2 \right]^{1/2}.
\label{omegatf}
\end{equation} 
Let us notice that the above frequencies are well defined in the entire region where $\omega_r ^2 \geq 0$ and
the radial motion is stable.

In order to relate the locally measured frequencies $\omega_r$ and $\omega_{\theta}$ to the ones measured by a distant observer one has to employ the
gravitational redshift transformation: 
\begin{equation}
\Omega_{r , \theta} = \frac{\omega_{r , \theta}}{\dot{t}} = \frac{f}{E} \omega_{r , \theta},
\label{Omrt}
\end{equation}
where $E$ is defined in (\ref{EK}). In the Schwarzschild case, we obtain the well known results
\[
\Omega_r^2 = \frac{r-3}{2r^4} \; , \quad \Omega_{\theta}^2 = \frac{1}{2r^3}
\]
with $r$ rescaled to $2M$.

\begin{figure}[H]
\centering
\includegraphics[width=0.4\textwidth]{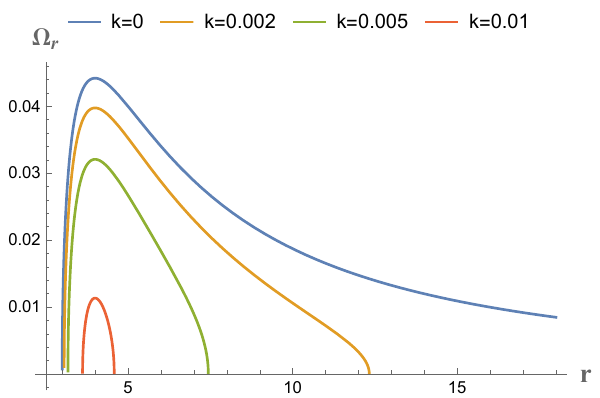}
\includegraphics[width=0.4\textwidth]{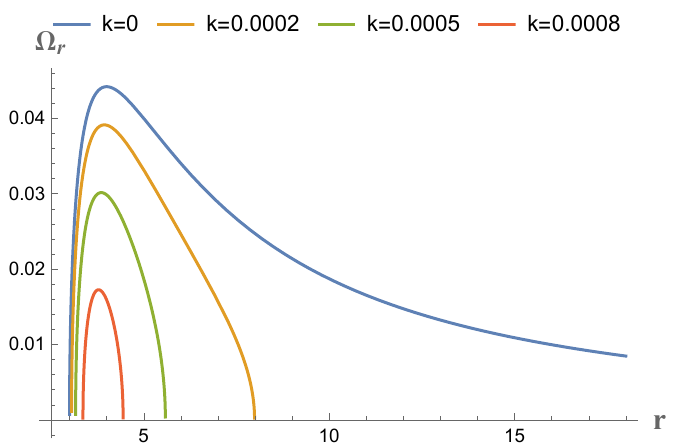}
\caption{The radial frequency $\Omega_r$ as a function of $r$, for different values of $k$. The values of the parameter $p$ are: $p=1$ in the left panel and $p=2$ in the right panel.
}.
\label{FigOmr}
\end{figure}

\begin{figure}[H]
\centering
\includegraphics[width=0.4\textwidth]{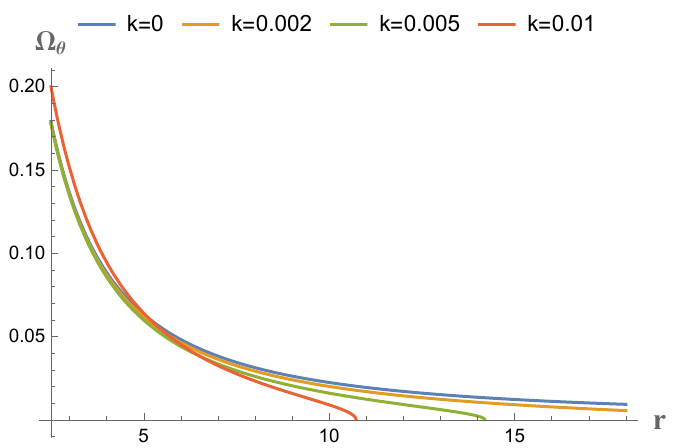}
\includegraphics[width=0.4\textwidth]{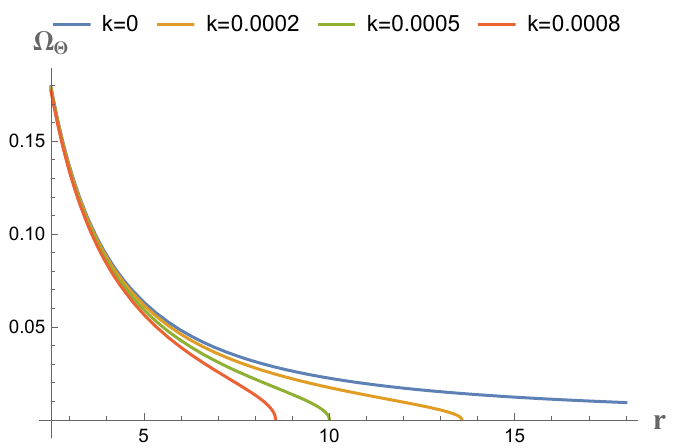}
\caption{The frequency $\Omega_{\theta}$ as a function of $r$, for different values of $k$. The values of the parameter $p$ are: $p=1$ in the left panel and $p=2$ in the right panel.
}.
\label{FigOmt}
\end{figure}

As an example, we represent the frequencies $\Omega_r$ and $\Omega_{\theta}$ in the figures \ref{FigOmr} and \ref{FigOmt}, for different values of $k$ and $p=1$ (the left panels) and $p=2$ (the right panels). 
One may notice that, as $k$ increases, the values of $\Omega_r$ and $\Omega_{\theta}$ get smaller and the range of $r$ allowing stable circular orbits, i.e.  $r \in [ r_{ISCO} , \, r_* ]$,  is shrinking. Indeed, with increasing $k$, $r_{ISCO}$ is increasing
and $r_*$ is decreasing, as a result of the presence of quintessence.
There is a critical (maximum) value of $k$, depending on $p$, above which the condition $\Omega^2_r > 0$ can not be satisfied and the system becomes unstable in the radial direction. 

\subsection{The periapsis shift}

Using the expressions of the frequencies derived in the previous section, one may compute the periapsis shift of the circular trajectory defined as:
\begin{equation}
\Delta \phi = 2 \pi \left[ \frac{\omega_{\varphi}}{\omega_r} -1 \right] .
\label{prec}
\end{equation}
For $q=0 $, the Kiselev black hole is recovered with $p=-(3w+1)$ \cite{Lungu:2025pgk}. In this particular case, the frequencies are: $\omega_r$ with the expression (\ref{omegar}) and
$\omega_{\theta} = \omega_{\varphi} =  \frac{L}{r^2}$, where $L^2 = \kappa$, with $\kappa$ defined in ({\ref{EK}).
The motion is prograde, with positive values of $\Delta \phi$ represented in the left panel of figure \ref{Per}. One may notice that, for large values of $r$, the behavior of $\Delta \phi$ deviates significantly from the Schwarzschild case where $\Delta \phi \to 0$, for $r \to \infty$ (the blue plot).
The periapsis shift $\Delta \phi$  is increasing with $k$ but the allowed range $r \in [ r_{ISCO} , r_* ]$ where it is defined is shrinking. Unlike the Schwarzschild case, for each $k$, there is a radial coordinate where $\Delta \phi$ has a minimum value.

\begin{figure}[H]
\centering
\includegraphics[width=0.4\textwidth]{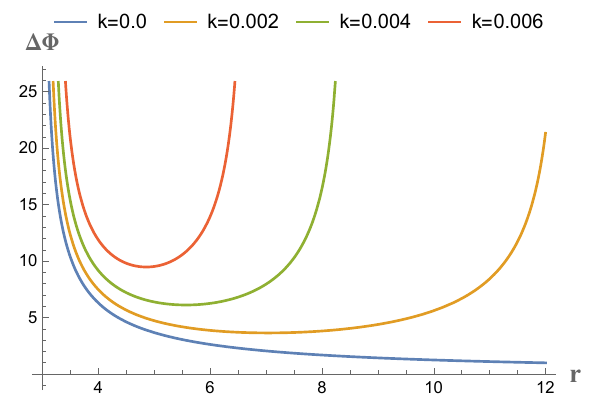}
\includegraphics[width=0.4\textwidth]{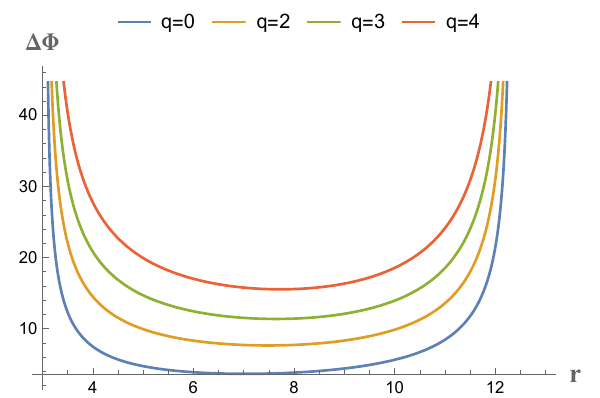}
\caption{{\it Left panel}. The periapsis shift defined in (\ref{prec}), as a function of $r$, for $q  =0$ and different values of $k$. {\it Right panel}.  The periapsis shift as a function of $r$, for $k=0.002$ and different values of $q$. We considered $p=1$.}
\label{Per}
\end{figure}
Once the parameter $q$ related to the electric and magnetic charges comes into place, the frequency $\omega_{\varphi}$ defined in (\ref{omtf}) is increasing with $q$ and this leads to a significant increase of the periapsis shift (see the right panel of the figure \ref{Per}). For a given value of $k$, the shape of the plots is similar to the ones in the left panel, but they are shifted up to larger values of $\Delta \phi$. Similarly to the Schwarzschild or Kiselev black holes, the motion is always prograde.
One may conclude by saying that $\Delta \phi$ is highly sensitive to the model's parameters and may be used to analyze the deviations from Schwarzschild geometry induced by the presence of nonlinear electromagnetic field in the power-Maxwell theory.

\subsection{Epicyclic resonances}

The expressions of radial and latitudinal epicyclic frequencies have been used to explain the
high
frequency (HF) of quasi-periodic oscillations (QPOs) of the
X-ray power density observed in microquasars.
These are usually
detected with the twin peaks which have the frequencies ratio close to 3:2 \cite{Remillard:2006fc}.
One of the first models is based on the concept of
orbital resonance and has identified the up and low resonant frequencies with $\Omega_U = \Omega_{\theta}$ and $\Omega_L = \Omega_r$
\cite{Abramowicz:2001bi}. The condition $\eta = \Omega_{\theta} / \Omega_r =3/2$ leads to the corresponding resonance radial coordinate $r_{res}$ and to the values of the frequencies.
Finally, by comparing them with available data, one may impose constrains on the model's parameters.

In the followings, let us consider $p>-1$ and employ the expressions (\ref{omegar}) and (\ref{omtf}) to compute the quantity $\eta$.
An example is given in the figure \ref{eta}. In the left panel, the radial dependence of $\eta$ is displayed, for different values of $k$. In the allowed range of $r$, the quantity $\eta$ is above 1. This is expected because the trajectories are always prograde, meaning $\Omega_{\theta} = \Omega_{\varphi} > \Omega_r$. Also, one may notice that $\eta$ is increasing when the parameter $k$ increases. For small values of $k$, there may be two intersections of the dashed black horizontal line that correspond to the resonance value $\eta =3/ 2$ with $\eta-$plots and these give the numerical values of the resonance radial coordinate $r_{res}$. The existence of a second 3:2 resonance, at large radii, is an effect of the nonlinear magnetic field in the power-Maxwell theory.
One may notice that $\eta-$values below $3/2$ require very small values of $k$, i.e. $k \leq 0.0016$.

\begin{figure}[H]
\centering
\includegraphics[width=0.45\textwidth]{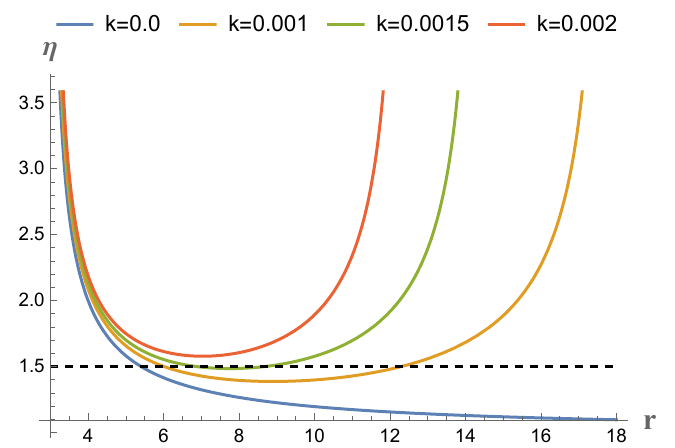}
\includegraphics[width=0.45\textwidth]{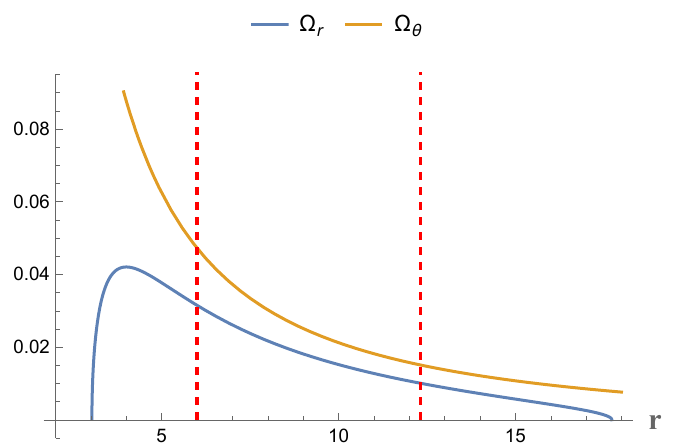}
\caption{{\it Left panel.} The ratio $\eta$ as a function of $r$, for different values of $k$. The dashed horizontal line corresponds to $\eta =3/2$.
{\it Right panel.} The frequencies $\Omega_r$ and $\Omega_{\theta}$ plotted against $r$, for $p=1$ and $k=0.001$. The two vertical dashed red lines correspond to $\eta =3/2$.
We considered $p=1$ and $q=10^4 k^2$.}
\label{eta}
\end{figure}

In the right panel of the figure \ref{eta}, we represented the frequencies $\Omega_r$ and $\Omega_{\theta}$ computed with (\ref{Omrt}) for the observer located at infinity. The two vertical dashed red lines correspond to the values of $r_{res}$ where $\eta =3/2$.

Recently, other combinations between the frequencies $\Omega_r$ and $\Omega_{\theta}$ have been taken into account. For example, the epicyclic resonance ($ER$) models denoted by $ER \overline{1,5}$ have been intensively used for interpreting the QPOs data. As an example, let us consider the $ER4$-model and define the frequency pairs \cite{StuchlikKolos:2016ER}:
\begin{equation}
\nu_U = \Omega_{\theta}+\Omega_r \; , \quad \nu_L = \Omega_{\theta} - \Omega_r
\label{nus}
\end{equation}
and the corresponding ratio $ \zeta = \nu_U/\nu_L$.
We shall express the frequencies in standard units as: 
\[
\nu [Hz]  = \frac{c^3}{2 \pi G M_S} \frac{M_S}{M}\Omega 
\]
and 
the expressions of $\nu_U$ and $\nu_L$ will be computed with $\Omega_r$ and $\Omega_{\theta}$ given in (\ref{Omrt}).
For the fixed value $\zeta= \nu_U / \nu_L =3/2$, one may find pairs $\lbrace k , r_{res} \rbrace$, using the contour plot given in the figure \ref{zeta}. For each value of $k < 0.009$, one may find two values of $r_{res}$ leading to $\zeta =3/2$. Once the parameter $k$ is increasing, the two values of $r_{res}$ come closer to each other. 

\begin{figure}[H]
\centering
\includegraphics[width=0.35\textwidth]{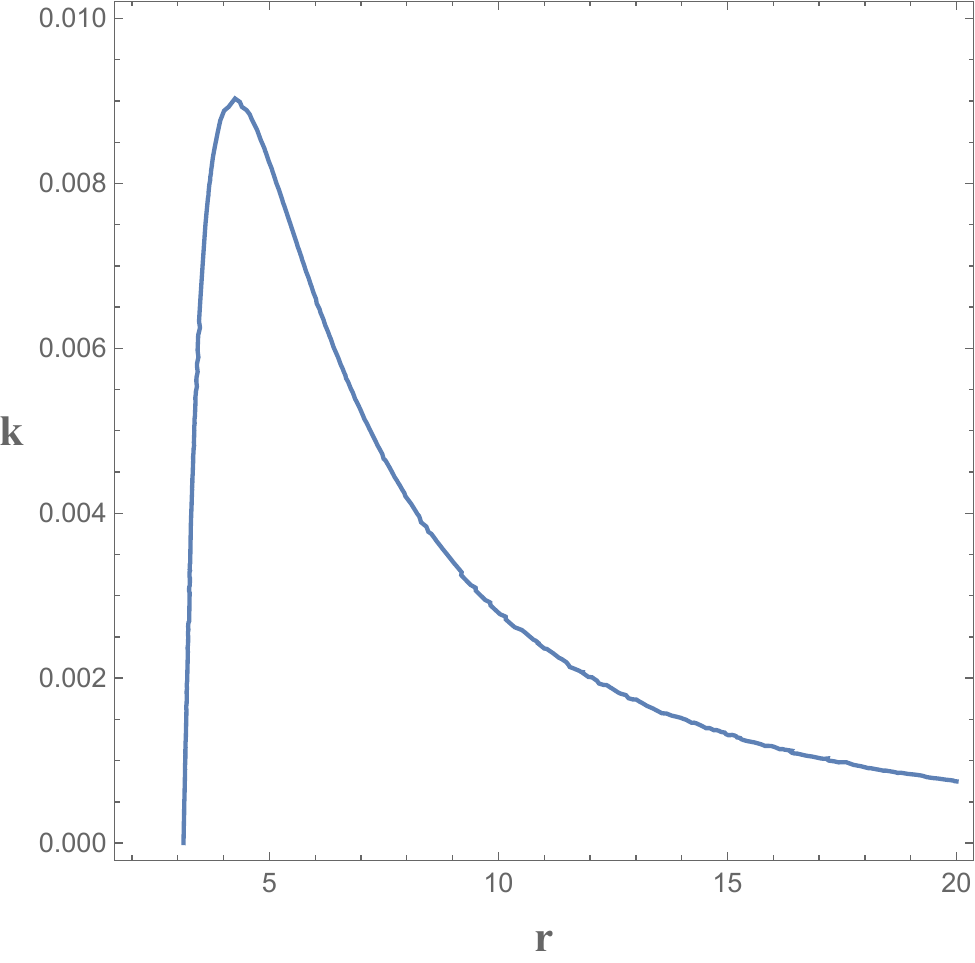}
\caption{Contour plot of $\zeta = 3/2$ for different values of $k$ and $r$.
We considered $p=1$ and $q=10^4 k^2$.}
\label{zeta}
\end{figure}

The mutual behavior of the frequencies $\nu_U$ and $\nu_L$ has been represented for different values of $k$ and $p=1$,  in the left panel of the figure \ref{nus1}. The experimental value $\zeta = 1.5$ is indicated by a dashed red line. 
Also, the dependence of the ratio $\zeta = \nu_U/\nu_L$ on the radial coordinate is represented in the right panel. In $r=r_{ISCO}$, the frequency $\Omega_r$ vanishes and $\zeta =1$.
As it has been pointed out previously, for small $k$ values, there are two resonant radii given by the intersections of the horizontal dashed red line corresponding to $\zeta =3/2$ with each plot. The parameter $k$ may increase up to a maximum value, $k_{max} =0.00933$, for which the horizontal dashed red line is tangent to the $\zeta-$curve and therefore there is only one resonance radial value $r_{res} =4.2$. For $k> k_{max}$, the experimental value $\zeta \approx 1.5$ can not be reached (see the red plot in the figure \ref{nus1}).

\begin{figure}[H]
\centering
\includegraphics[width=0.38\textwidth]{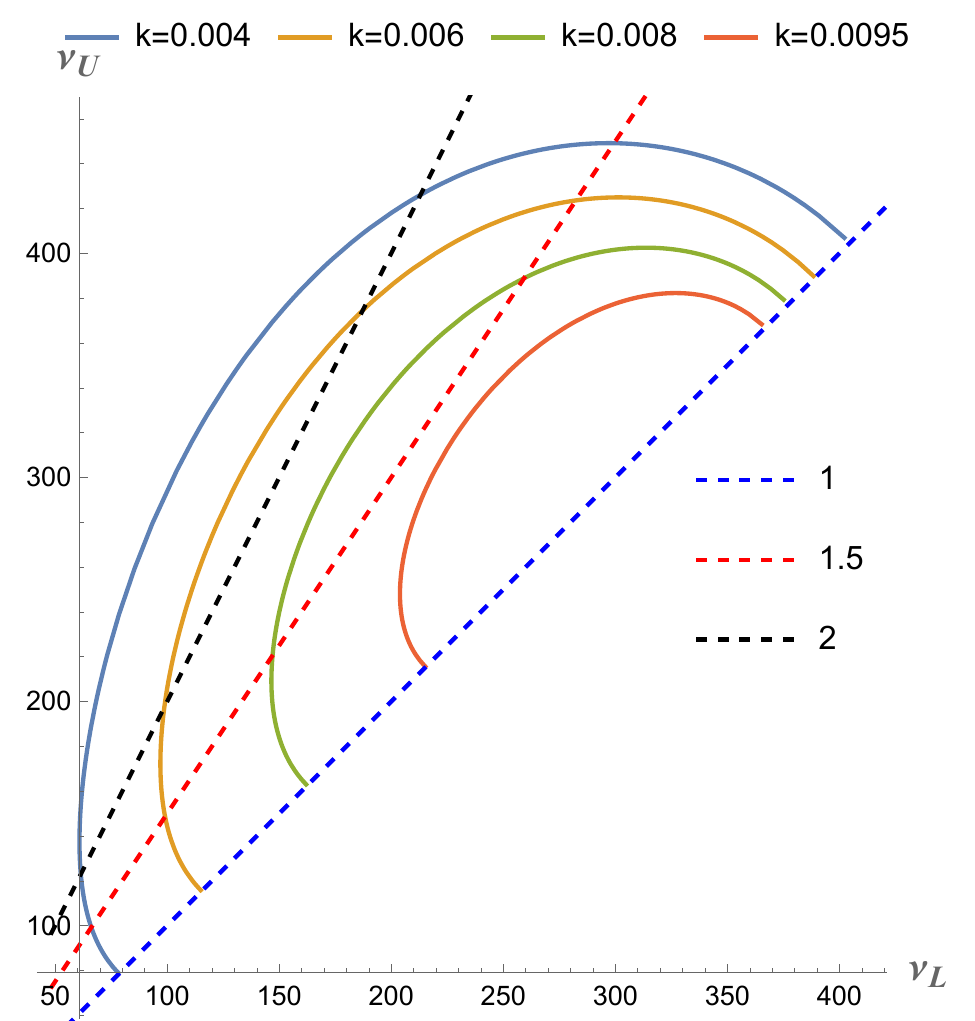}
\includegraphics[width=0.55\textwidth]{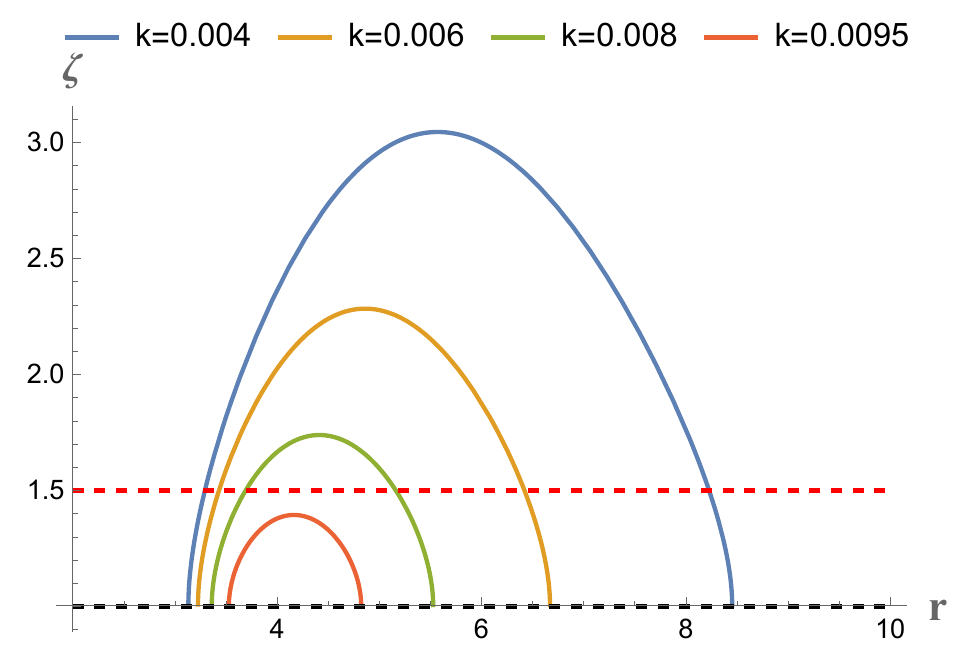}
\caption{{\it Left panel}. Parametric plot of $\lbrace \nu_U , \nu_L \rbrace$ defined in (\ref{nus}), for different values of $k$. The dashed lines corresponds to $\zeta =1$, $\zeta =3/2$ and $\zeta =2$.
{\it Right panel.} The radial profile of the ratio $\zeta = \nu_U/\nu_L$. The horizontal dashed lines correspond to $\zeta =1$ and $\zeta =3/2$. We considered $M/M_S = 10$, $p=1$ and $q=10^4 k^2$.}
\label{nus1}
\end{figure}

\section{Conclusions}

The present work is devoted to the analysis of the orbital dynamics of charged particles evolving around a black hole whose metric has been obtained within a reinterpretation of the Kiselev geometry in the context of nonlinear electrodynamics theories \cite{Dariescu:2022kof}.
The geometry is sourced by a magnetic monopole and 
the Kiselev parameter $k$ is related to the magnetic charge as in (\ref{kQm}). In the metric (\ref{f}), one may consider different values of the parameter $p$, but the case corresponding to $p=1$ that leads to a simplification of the metric function has been mainly considered.
The metric function allows the existence of two horizons, namely the black hole horizon $r_-$ and an effective cosmological horizon and the range of the radial coordinate is $r \in [ r_- , r_+ ]$. Once the value of the parameter $k$ is increasing, the two horizons come closer to each other and the range of the radial coordinate vanishes for some maximum critical value of $k$, which is depending on $p$.

Using the equations of motion for the charged test particles we have analyzed the polar and the radial motions of a charged particle and conditions for stable circular orbits have been found.
For example, for $p=1$, when $k$ is increasing, the value of $r_{ISCO}$ increases from $r_{ISCO} = 6M$ (as in the Schwarzschild case) to $r_{ISCO} = 7M$ for $k=k_{max} = 0.00933$. The same behavior happens for $p=2$, where $k_{max} = \frac{16}{16875}$ for which $r_{ISCO} = \frac{15}{2} M$. The
sensitivity of the general motions around compact objects to the parameter $k$ and consequently to the charge parameter $q$ 
may be attributed to a
repulsive effect on the trajectories of charged particles.
The stable circular orbits are located on Poincar\'e cones whose opening angle and orientation are controlled by the values of the model's parameters. 

A special attention was given to the corresponding epicyclic frequencies and to the so-called resonances that may appear for specific relations between them. We noticed a strong influence of the parameter $k$ on the radial profile of the
Keplerian frequencies and on the periapsis shift  $\Delta \phi$.
The motion is prograde and the behavior of $\Delta \phi$ deviates significantly from the Schwarzschild case. Thus, $\Delta \phi$  is increasing with $k$ but the allowed range $r \in [ r_{ISCO} , r_* ]$ where it is defined is shrinking. Unlike the Schwarzschild case, for each $k$, there is a radial coordinate where $\Delta \phi$ has a minimum value. In this respect, the influence of the parameter $k$ on the periapsis shift might
be one of the significant observational probes
of the geometry of the spacetime surrounding a black hole.

Finally, by using the observational data, one may find ranges for the parameter $k$. Obviously, one may expect that the constraints on the parameters exhibit variations when
different models are considered. As an illustrative example, we have used the $ER4$ model applied for the case corresponding to $p=1$.  

One important extension of the our results is a more in-depth study of the topological properties of circular orbits for charged or uncharged test particles in these backgrounds, along the lines of \cite{Song:2025vhw}, since the Kiselev black holes exhibit multiple horizons (black hole horizons and a cosmological horizon) similar to the de Sitter case. 

Work on these matters is in progress and it will be presented elsewhere.

\end{document}